# Nonreciprocal Quantum Meta-Holography

Hui Yang[1,†], Qiang Yang[2,†], Haotu He[1], Meiyu Peng[1], Minggui Liang[2], Hairong He[1], Feilong Yu[3], Ruibo Jin[1], Guanhai Li[3,*], Leman Kuang[1], Hailu Luo[2,*], Hui Jing[1,*]

[1] School of Physics and Electronics, Key Laboratory of Low-Dimensional Quantum Structures and Quantum Control of Ministry of Education, Hunan Normal University, Changsha, 410081, China

[2] Laboratory for Spin Photonics, School of Physics and Electronics, Hunan University, Changsha 410082, China

[3] State Key Laboratory of Infrared Physics, Shanghai Institute of Technical Physics, Chinese Academy of Sciences, 500 Yu Tian Road, Shanghai, 200083, China

*† These authors contributed equally to this work.*

* *Corresponding authors:* ghli0120@mail.sitp.ac.cn (GL); hailuluo@hnu.edu.cn (HL); jinghui73@foxmail.com (HJ)

## Abstract

Quantum wavefront manipulation can transcend classical optical limits, establishing new paradigms for next-generation quantum imaging, high-dimensional quantum communication and quantum precision sensing. However, due to the intrinsic time-reversal symmetry, all the existing platforms are limited to be reciprocal. Here, we show how to break the reciprocity by integrating magneto-optic polarization entanglement modulation with meta-optics. The underlying mechanism arises from broken time-reversal symmetry induced by the magneto-optic modulation, which decouples the forward and backward quantum transmission matrices of the system. We choose nonreciprocal quantum meta-holography as a typical example and our experimental results agree well with numerical ones, confirming that quantum holographic framework achieves signal-to-noise ratios that significantly outperform classical counterparts. Moreover, we further use this nonreciprocal quantum platform for high-security information transmission in a practical scenario with complex background noise. This work builds the first bridge between quantum science, meta-optics, and nonreciprocal physics, opening up a new route for noise-resistant and direction-dependent quantum science and technology.

**Introduction.**—Holography, since its inception by Gabor [1], has revolutionized the way we record and reconstruct optical wavefronts, underpinning a wide range of applications including microscopic imaging [2–4], interferometric metrology [5, 6], data storage and information security [7, 8]. Extending this concept to the quantum regime, i.e., quantum holography, has enabled the reconstruction of entangled wavefunctions and shows potential for high-dimensional quantum information processing [9–16]. By leveraging entangled photon pair and coincidence detection, quantum holography achieves high-fidelity imaging at ultra-low photon flux, effectively suppressing incoherent background noise and avoiding thermal damage to delicate optical devices [17, 18]. However, conventional implementations of quantum holography rely on discrete bulky optical elements (e.g., polarizers, lenses, and spatial light modulators), which suffer from strict alignment, poor scalability and limited multiplexing channels. The emergence of metasurfaces [19–26], 2D spatially arrayed subwavelength nanostructures, provides a transformative approach to overcome these limitations, enabling scalable, multi-channel, high-dimensional, and ultrahigh spatial resolution quantum holographic systems [27–30]. Furthermore, metasurface-empowered quantum holography has been advanced to enable entanglement-assisted quantitative phase imaging without reliance on iterative phase-retrieval algorithms [31, 32].

Despite these compelling advances in metasurface-enabled quantum holography, its intrinsic time-reversal symmetry results in the reciprocity of quantum information processing, rendering bidirectional optical pathways completely reversible and indistinguishable in propagation behavior. This creates a fundamental conflict: emerging techniques such as secure communication and networks require non-reciprocity [33–39], which enables unidirectional information flow to block backward environmental noise and prevent information leakage [40–42]. To circumvent the reciprocity limitation, pioneering efforts have been devoted to exploring nonreciprocal quantum phenomena on diverse photonic platforms, including one-way single-photon blockade [43], nonreciprocal parametric amplification [44], and nonreciprocal quantum entanglement [45–47]. However, the integration of non-reciprocity into a quantum meta-holography platform, as a core technological engine of quantum techniques, has not been realized. This unaddressed gap severely restricts the development of directional, anti-eavesdropping, and scalable quantum holographic systems for practical secure quantum information processing scenarios.

Here we introduce a hybrid platform integrating dielectric metasurfaces with a customized magneto-optic modulator (MOM) to break time-reversal symmetry, thereby enabling the first experimental demonstration of nonreciprocal quantum meta-holography. The MOM delivers direction-dependent polarization rotation that decouples the forward and backward transfer matrices of the entire system, facilitating nonreciprocal reconstruction of quantum holographic images. By altering the configuration of the MOM, our platform supports two distinct nonreciprocal entangled operating regimes: a unidirectional regime and a bidirectional regime. Experimental results show excellent consistency with numerical simulations and confirm that quantum holographic framework achieves superior signal-to-noise ratio (SNR) compared with classical holography under identical photon flux. Moreover, we establish an image correlation-based information nonreciprocity metric to quantitatively characterize the asymmetry of quantum holography. Leveraging the intrinsic ultra-low-photon and nonreciprocal imaging capability of the proposed platform, we further demonstrate secure and robust information delivery in a practical scenario with complex background noise. Notably, our proposed nonreciprocal quantum meta-holography serves as a representative paradigm for asymmetric quantum wavefront manipulation and can be generalized to diverse wavefront modulation functionalities.

**Operation principle.**—Figures 1(a) and 1(b) schematically show classical meta-holography versus the proposed nonreciprocal quantum meta-holography. In classical meta-holography, reciprocal imaging is observed, i.e., the reconstructed holographic images are identical regardless of whether the incident laser beam propagates in the forward or backward direction. Figure 1(b) schematically illustrates the fundamental principle of nonreciprocal quantum entanglement meta-holography. The proposed scheme consists primarily of a polarization-entangled photon pair, a terbium gallium garnet (TGG) crystal subjected to an external magnetic field, and a polarization-multiplexed metasurface hologram.. The polarization-entangled photon pair $|\Omega\rangle = (|H\rangle_i|H\rangle_s + |V\rangle_i|V\rangle_s)/\sqrt{2}$ is generated by the spontaneous parametric down-conversion (SPDC) process, where $|H\rangle$ and $|V\rangle$ represent the horizontally and vertically polarized states, and the subscript $i$ $(s)$ represents the idler (signal) photon [48, 49]. The metasurface positioned in the signal arm is elaborately engineered to produce polarization-multiplexed holographic patterns on the observation plane (Appendix A1). The TGG placed in the idler arm breaks time-reversal symmetry, thereby enabling nonreciprocal manipulation of polarization-entangled photon pairs. This enables the realization of nonreciprocal quantum entangled meta-holography, as illustrated in Fig. 1(b). Distinct quantum entangled holographic patterns of a “cat” and a “cloud” are reconstructed when the photon pair travels through the system along the forward and backward paths, respectively. Compared with classical meta-holography, the nonreciprocal quantum meta-holography exhibits several advantages, including extreme weak-light illumination, bidirectional multiplexing capability, and intrinsic background noise immunity.

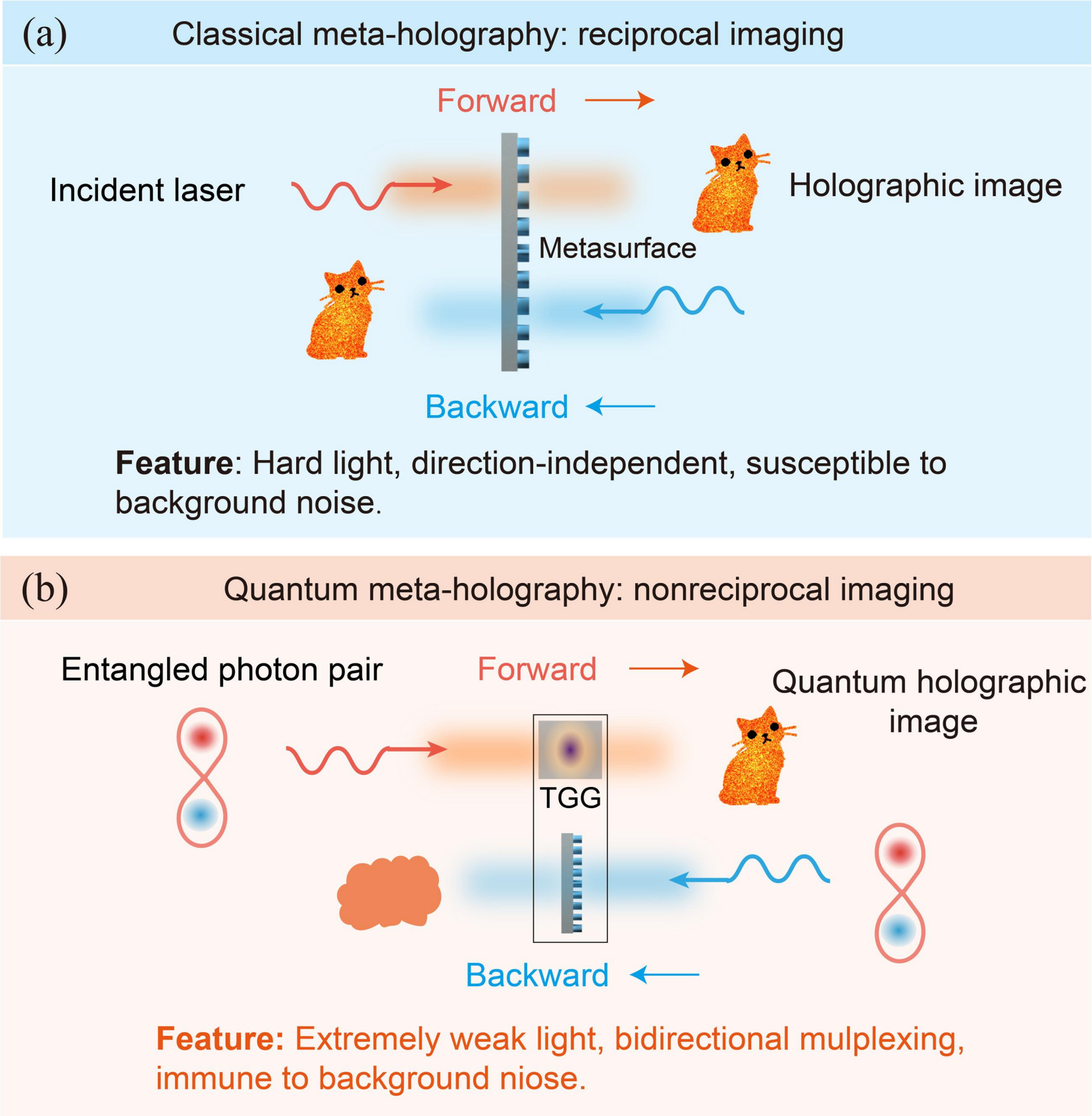

***Figure 1.*** *Comparison of classical meta-holography and nonreciprocal quantum meta-holography. (a) Schematic illustration of classical meta-holography, which exhibits reciprocal imaging—the reconstructed holographic images are identical when the incident laser beam propagates in the forward and backward directions. (b) Schematic illustration of the nonreciprocal quantum entangled holographic platform. When the entangled photon pair traverses the system along the forward and backward propagation directions, quantum entangled holographic images of a “cat” and a “cloud” are reconstructed accordingly.*

To experimentally demonstrate the nonreciprocal quantum meta-holography, we constructed an experimental test platform, as shown in Fig. 2. Polarization-entangled photon pairs are first produced through SPDC with a 405-nm pump laser on a periodically poled $KTiOPO_4$ (PPKTP) crystal. To assess the quality of the generated polarization-entangled state, we performed the two-photon polarization interference measurement (Appendix A2). The measured interference fringe visibility reaches $96\%$, far exceeding the critical threshold of $71\%$ required to violate Bell’s inequality [50]. The two entangled photons are then separated by a polarization beam splitter and subsequently directed into the idler and signal arms, respectively. The photon in the idler arm is directed to a single-photon counting module (SPCM), which serves as a trigger for time-gated coincidence detection on an intensified charge-coupled device (ICCD) placed in the signal arm. Then, the photon is transmitted through the metasurface and its spatially resolved holographic image is recorded by the ICCD. The MOM, composed of a TGG crystal with customized polarizer, is placed in the idler arm to project the photons (from forward or backward directions) onto different polarization states prior to detection. Then, the metasurface samples are fabricated using electron-beam lithography and electron-beam evaporation, following the now-standard procedure (see fabrication details in Materials and Methods). Figures 2(b) and 2(c) show the overall and enlarged top-view scanning electron microscopy (SEM) images of the fabricated two meta-devices (labeled as $M_1$ and $M_2$).

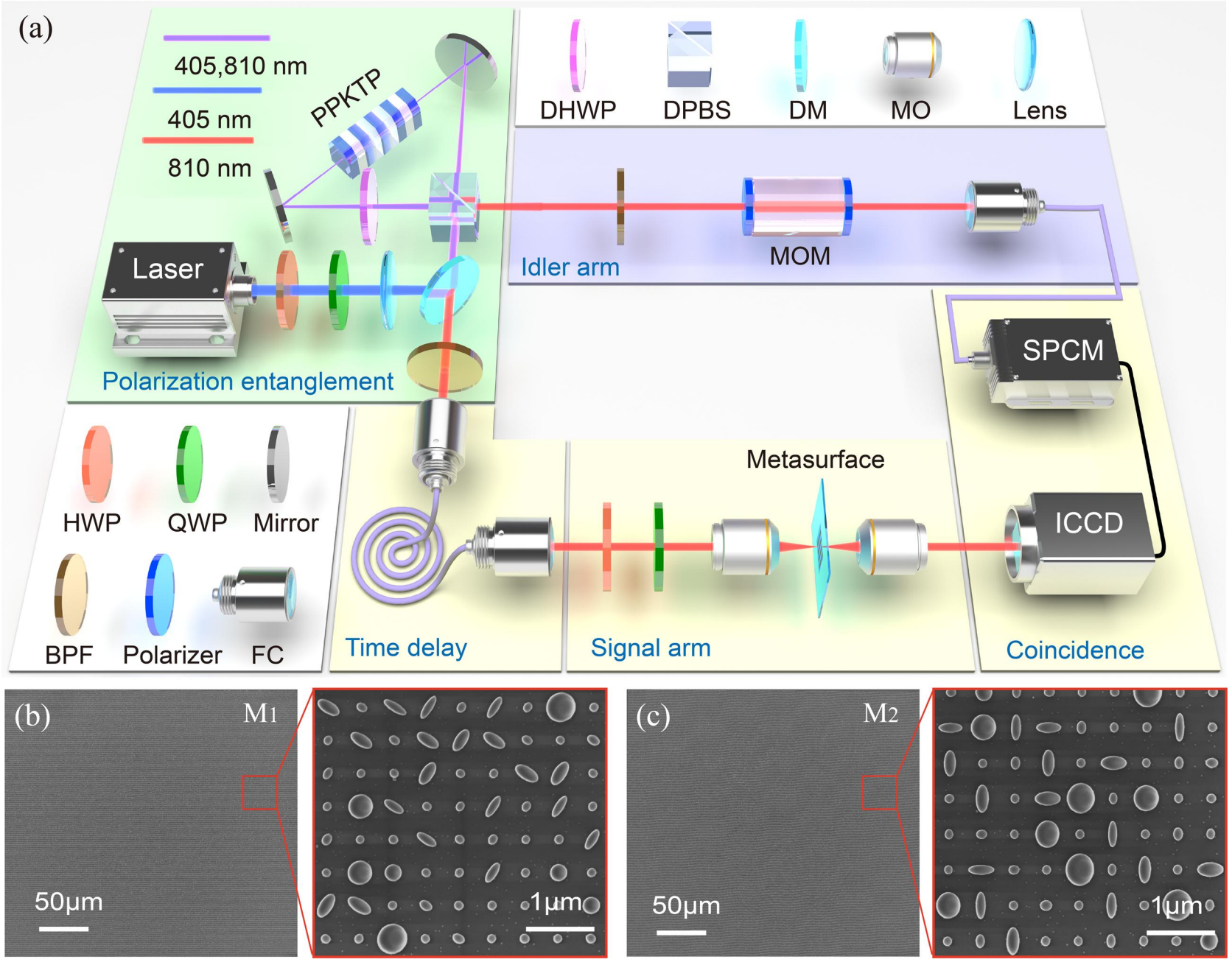

***Figure 2.*** *Experimental setup and the fabricated metasurface samples. (a) Experimental setup for quantum entangled hologram characterization. A 405-nm laser shines on a PPKTP crystal to generate polarization-entangled photon pairs. The signal photon interacts with the metasurface, and the generated holographic image is captured by the camera, which is correlated with the idler photon detection. HWP, half-wave plate; QWP, quarter-wave plate; DM, dichromatic mirror; DPBS, dual-wavelength polarization beam splitter; DHWP, dual-wavelength half-wave plate; PPKTP, periodically poled $KTiOPO_4$; FC, fiber coupler; BPF, band-pass filter; MOM, magneto-optic modulator; SPCM, single photon counting module; ICCD, intensified charge-coupled device. (b), (c) Overall and enlarged top-view SEM images of the fabricated two metasurface samples, which are labeled as $M_1$ and $M_2$. The scale bars are 50 and 1 $\mu$m, respectively.*

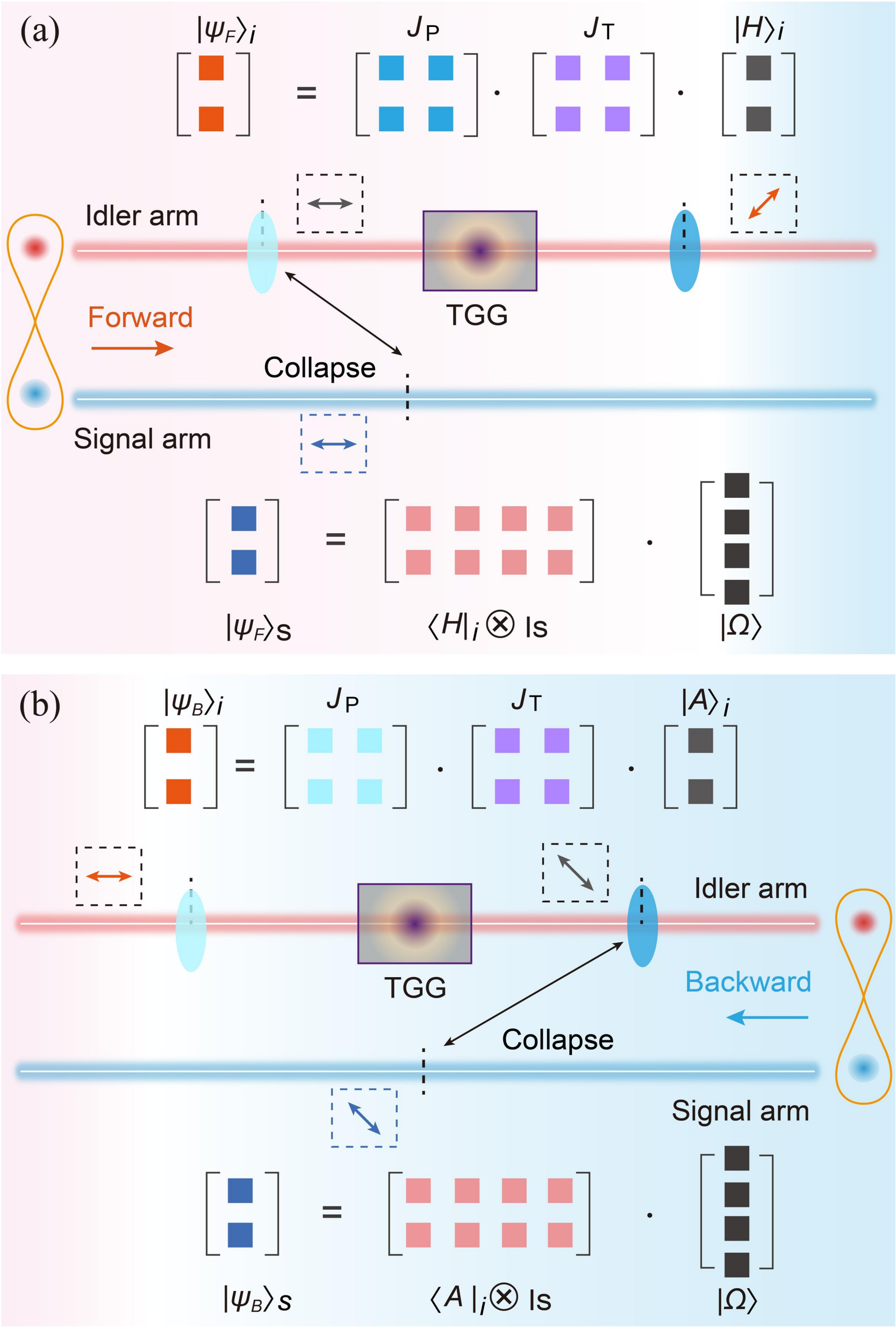

***Figure 3.*** *Nonreciprocal polarization entangled evolution process with simple matrix expression. (a) and (b) Different polarization entanglement states can be obtained with entangled photon pair traverses along the forward and backward propagation directions.*

To elucidate the underlying physical principles governing nonreciprocal polarization entanglement modulation, we perform rigorous analytical derivations based on Jones matrix theory (Appendix A3). To visualize this, we employ matrix multiplication to model the nonreciprocal polarization-entangled state evolution process, as depicted in Figs. 3(a) and 3(b). Here we demonstrate the unidirectional nonreciprocal regime, in which the MOM comprises a pair of polarizers and a TGG crystal subjected to an external magnetic field. When the entangled photon pair traverses along forward direction, The photon of the idler arm is selected as $|H\rangle_i$ by polarizer $P_1$ ($\theta_1 = 0$), where $\theta_1$ is the angle between the principal axis of the polarizer and the $x$-axis. Noting that, when the photon of the idler arm is selected by polarizer $P_1$, the photon of the signal arm is collapsed. Owing to quantum entanglement, measurement of the idler photon makes the signal photon collapses to a corresponding polarization state as

$$|\psi_F\rangle_S = \langle H|_i|\Omega\rangle = |H\rangle_s \tag{1}$$

In this process, the polarizer $P_1$ acts as a polarization generator, and its effect does not need to be considered in the total Jones matrix of MOM. Hence, the Jones matrix of the MOM in the idler arm can be expressed as

$$J_F = J_P(\theta_2) \cdot J_T(\theta_T) \tag{2}$$

where $\theta_2$ denote the angle between the principal axis of the polarizer and the $x$-axis, and $\theta_T$ is the Faraday rotation angle induced within the TGG crystal. (Appendix A2). The output polarization state of photon in the idler arm is given by

$$|\psi_F\rangle_i = J_F|H\rangle_i = |D\rangle_i \tag{3}$$

where $|D\rangle$ represents the linearly polarized (LP) light with polarization angle of 45 degrees with respect to $x$-axis. The photon in the idler arm serves as a trigger for time-gated coincidence detection on an ICCD placed in the signal arm.

Subsequently, the signal photon interacts with the polarization-multiplexed metasurface hologram, generating a predesigned quantum-entangled holographic image. For backward-propagating entangled photon pair, the corresponding physical quantities can be deduced via a similar process (Appendix A3). Critically, time-reversal symmetry is intrinsically broken along the idler photon path. This asymmetry induces stark discrepancies in the reconstruction of quantum holographic patterns for forward and backward propagation, thereby establishing the foundational principle underlying nonreciprocal quantum meta-holography.

**Implementation of nonreciprocal quantum meta-holography.**—We numerically and experimentally demonstrate two distinct operating regimes of nonreciprocal quantum entanglement meta-holography. We classify the two working modes as the nonreciprocal unidirectional regime and the nonreciprocal bidirectional regime by virtue of their distinct holographic reconstruction behaviors. In the nonreciprocal unidirectional regime, a high-quality entangled holographic image can be reconstructed exclusively under forward illumination, whereas backward incident entangled photons cannot produce observable holographic reconstruction. In the nonreciprocal bidirectional regime, distinct entangled holographic patterns are reconstructed for forward and backward propagation, respectively. As elaborated in the preceding design principles, these two operating regimes of nonreciprocal control can be realized by modifying the configuration of the MOM. Accordingly, the two metasurfaces are elaborately engineered to support specific polarization-multiplexed functionalities. The polarization-dependent response of the meta-hologram can be expressed mathematically as

$$M_s = \alpha_1 e^{i\varphi_1}|\beta\rangle_s\langle\beta|_s + \alpha_2 e^{i\varphi_2}|\gamma\rangle\langle\gamma|_s \tag{4}$$

where $\alpha_1$ and $\alpha_2$ represent the complex weighting amplitudes under a specific orthogonal LP basis (i.e., $|\beta\rangle$ and $|\gamma\rangle$), respectively. The exponential terms $\varphi_1$ and $\varphi_2$ denote the holographic phase profiles imparted onto the orthogonal LP channels of the metasurface. For the nonreciprocal unidirectional regime, we set the orthogonal LP basis as $|D\rangle$ and $|A\rangle$. Accordingly, a cartoon ‘cat’ is selected as the target object in the $|D\rangle$ channel. To unify the holographic performance in both classical and quantum regimes, we introduce a random phase distribution in the $|A\rangle$ channel, ensuring no holographic patterns appear in the observation plane. For the nonreciprocal bidirectional regime, the orthogonal LP basis of $|H\rangle$ and $|V\rangle$ along with two target objects of a cartoon “cloud” and a “hand” are selected.

Figure 4(a) shows the numerical calculated, classical measured and quantum measured holographic images of meta-hologram $M_1$. Leveraging the established experimental platform, we characterize entangled holographic reconstructions for polarization-entangled photon pairs illumination along forward and backward propagation paths, respectively. As the entangled photon pair traverses the system along the forward propagation direction, a quantum entangled holographic image of a “cat” is reconstructed. Correspondingly, as the entangled photon pair traverses backward, the photon in the idler arm is completely blocked by the MOM. With no photon reaching the ICCD to serve as a trigger, the camera captures no holographic image from the signal photon. As expected, the holographic reconstruction operates in a nonreciprocal unidirectional regime. Figure 4(b) shows the corresponding numerical, classical and quantum results of meta-hologram $M_1$. It can be observed that the holographic reconstruction operates in a nonreciprocal bidirectional regime, in which distinct entangled holographic images of a “cloud” and a “tree” are reconstructed under forward and backward entangled photons illumination, respectively. Furthermore, numerically and experimentally reconstructed holographic patterns show remarkable consistency across both operating regimes (Appendix A4). The small discrepancies between the experimental and the numerical results can be attributed to fabrication deviations and measurement errors. It is noteworthy that classical meta-holograms generally satisfy Lorentz reciprocity, nevertheless, appropriate polarization engineering can yield holographic images identical to those of quantum counterparts (Appendix A5).

Quantum entangled meta-holography outperforms classical meta-holography by virtue of entangled photons coincidence detection, which suppresses incoherent background noise and enables higher SNR holographic reconstruction under ultraweak photon flux. To verify this, we calculate the SNR of holographic imaging under the direct acquisition and heralded acquisition operational modes, which are termed the classical and quantum modes, respectively (Appendix A6). Figure 4(c) illustrates the SNR of the classical and quantum modes at different photon counting conditions. It can be observed that, at identical photon flux, the quantum holographic imaging mode indeed exhibits higher SNR values than its classical counterpart. For nonreciprocal quantum meta-holography, we define information nonreciprocity factor $\tau$ to quantify the asymmetry between forward and backward reconstructed images (Appendix A7). Figure 4(d) plots the information nonreciprocity factor $\tau$ for the two distinct nonreciprocal operating regimes. For the unidirectional nonreciprocal regime, the forward and backward target holographic patterns are completely different, pushing the information nonreciprocity factor close to unity. The information nonreciprocity factor is relatively low for the bidirectional nonreciprocal meta-holography, as the target images are partially overlap.

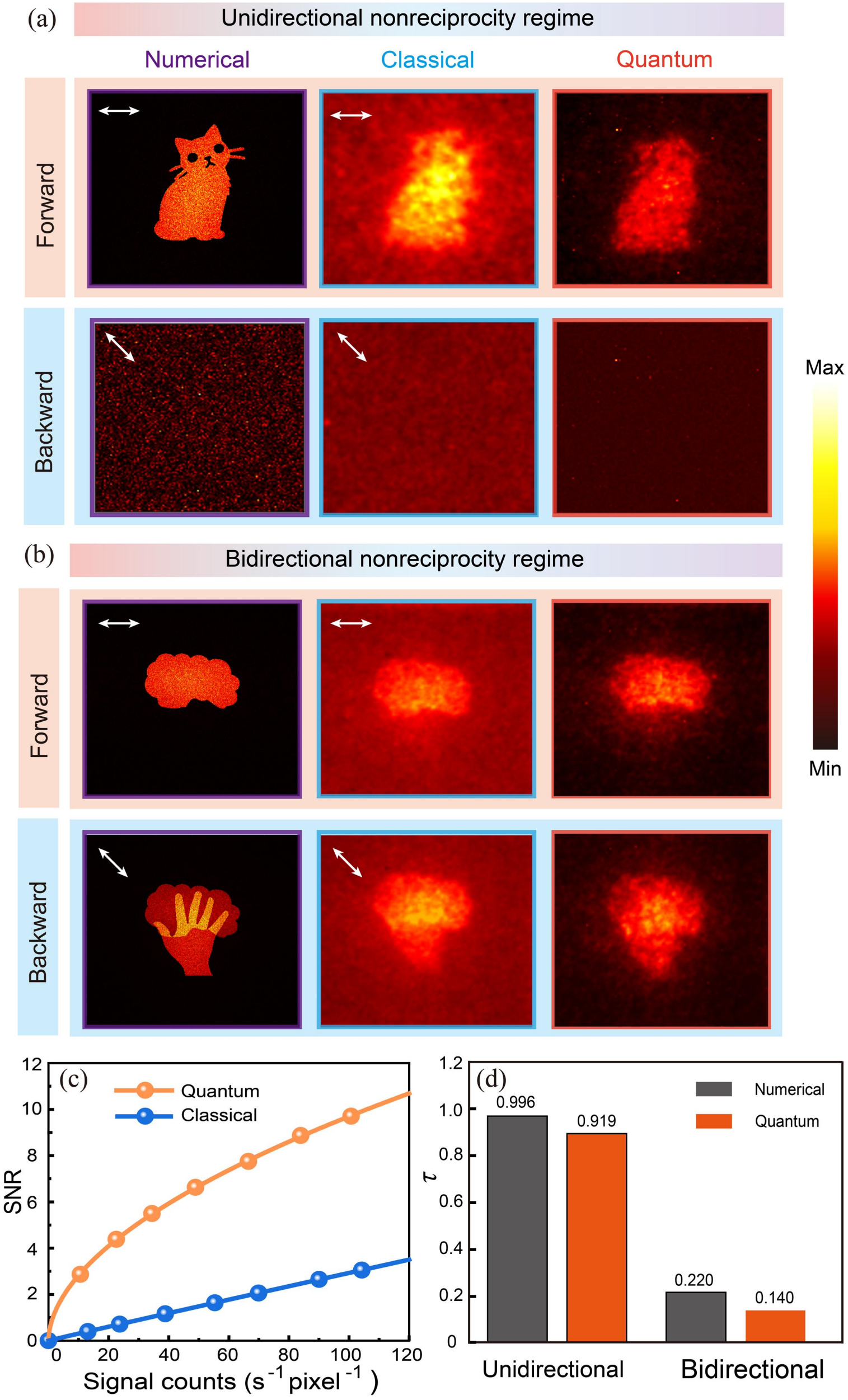

***Figure 4.*** *Experimental characterization of the nonreciprocal quantum entanglement meta-holograms. (a), (b) The numerically calculated holographic patterns, measured classical holographic patterns and measured entangled holographic images of the two meta-holography for polarization-entangled photon pairs incident from the forward and backward directions, respectively. (c) Measured signal-to-noise ratio (SNR) of classical and quantum meta-holography under different photon flux. (d) Information nonreciprocity factor of the proposed two distinct nonreciprocal entangled meta-holography.*

The proposed nonreciprocal quantum meta-holography exhibits promising potential for various quantum information processing applications [51, 52], owing to its unidirectional information flow to block noise and prevent information leakage. As a proof of concept, we demonstrate a highly concealed and secure optical information transmission scheme in a practical scenario with complex background noise (Appendix A8).

**Discussion.**—In summary, we have experimentally realized nonreciprocal quantum meta-holography via a hybrid architecture combining metasurfaces with a customized MOM. Direction-dependent polarization rotation introduced by the MOM breaks time-reversal symmetry and decouples the forward and backward quantum transmission matrices. This enables two distinct nonreciprocal quantum operating regimes: unidirectional and bidirectional holographic image reconstructions. The measured classical and quantum holographic images agree well with numerical results, and the quantum scheme achieves superior SNR that significantly outperform classical counterparts under identical photon flux. Capitalizing on the platform’s intrinsic background noise immunity and directional quantum information processing, we verify its feasibility for secure information transmission under a practical scenario with complex background noise. These results deepen the fundamental understanding of asymmetric propagation of quantum wavefunctions and offer a practical path toward direction-dependent secure quantum communication, quantum imaging and integrated quantum photonic devices.

Our proposed non-reciprocal quantum meta-holography is a representative example of asymmetric quantum wavefront manipulation, whose underlying modulation strategy can be extended to various wavefront control functions. Beyond information encoding, this nonreciprocal modulation strategy can be utilized to quantum imaging, where its directional response inherently suppresses backscattered noise, and to quantum metrology, in which directional entangled photons filtering improves the precision of final measurements.

**Data availability.**—The data that support the findings of his article are not publicly available. The data are available from the authors upon reasonable request.

**Acknowledgments.**—We acknowledge the financial support from the National Key R&D Program (Grant No. 2024YFE0102400), National Natural Science Foundation of China (Grants No. 62205250, No. 12421005, No. 12247105, No. 12604446, No. 62475069, No. 62575038, No. 12674362), Natural Science Foundation of Hunan Province (Grants No. 2026JJ20015, No. 2024JJ6318, No. 2025JJ50047), Quantum Science and Technology-National Science and Technology Major Project (Grant No. 2024ZD0301000), Postdoctoral Fellowship Program of CPSF (Grant No. GZB20260831).

# Appendix A1. The design of the metasurfaces

Here the metasurfaces are elaborately designed to realize the polarization-multiplexed meta-holograms with functionality of Eq. (1) in the main text. For the nonreciprocal quantum entanglement meta-holography, the polarization-dependent response of the meta-hologram can be expressed mathematically as

$$M_s = \alpha_1 e^{i\varphi_1}|\beta\rangle_s\langle\beta|_s + \alpha_2 e^{i\varphi_2}|\gamma\rangle\langle\gamma|_s \tag{A1}$$

where $\alpha_1$ and $\alpha_2$ represent the complex weighting amplitudes under specific orthogonal linearly polarized (LP) basis (i.e., $|\beta\rangle$ and $|\gamma\rangle$), respectively. The exponential terms $\varphi_1$ and $\varphi_2$ denote the imparted holographic phase profiles on the orthogonal LP channels of the metasurface. As a result, the metasurfaces are able to exhibit independent holographic images at the observe plane under specific orthogonal LP basis (i.e., $|\beta\rangle$ and $|\gamma\rangle$), respectively.

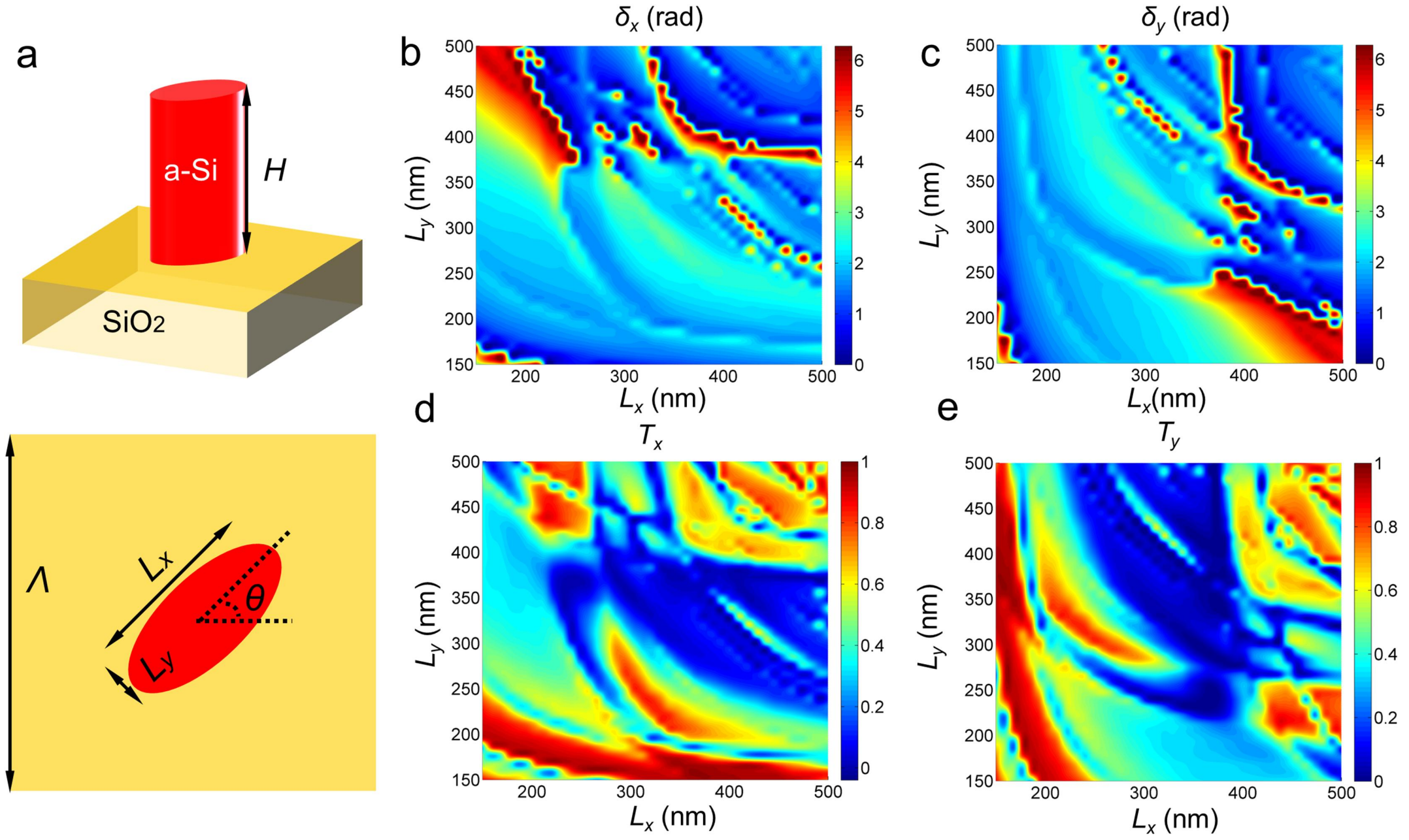

**Fig. A1 Transmission characteristic of the a-Si meta-atoms.** (a) Side view and top view of the meta-atom, which composed of an elliptical a-Si nanoblock on the $SiO_2$ substrate. (b) and (d) Phase shift and transmission as a function of meta-atom’s major and minor axes with $x$-LP incident light. (c) and (e) Phase shift and transmission as a function of meta-atom’s major and minor axes with $y$-LP incident light. In consideration of the practical manufacturing process, elliptical nanoblocks with lengths ($L_x$ and $L_y$) range from 150 nm to 500 nm are used.

Figure A1(a) illustrates the side and top views of the designed meta-atom comprising a α-Si elliptical nanoblock placed on a silica substrate. The detailed parameters include a subwavelength lattice constant $\Lambda = 600$ nm, height $H = 600$ nm and in-plane dimensions (major axis $L_x$, minor axis $L_y$ and the orientation angle $\theta$). Full-wave finite-difference time-domain simulations are conducted to investigate the transmission properties of the meta-atoms at operation wavelength of 810 nm. Figure A1(b-e) demonstrate the transmission properties of the meta-atoms, in which the simulated phase shifts and transmission of the meta-atoms as functions the major and minor axes of the meta-atom for the $x$-LP and $y$-LP incident lights. In these simulations, periodic boundary conditions are used along the $x$- and $y$-axes, and the perfectly-matched layer conditions are used along the $z$ axis. The results show that by varying the lateral dimension of the meta-atom from minimum to maximum, a required phase coverage of 0-2π can be achieved. Then, by using the optimization strategy [53], one can arbitrarily and independently manipulate the phase shifts of the two orthogonal LP basis by proper designing the three parameters of the meta-atom ($L_x$, $L_y$ and $\theta$).

## Appendix A2. Characterization of polarization entangled photon pairs

In the experiment, we employ a polarization-entangled photon source, where the performance of nonreciprocal quantum entanglement meta-holography relies on the quality of the generated entangled state. To characterize the quality of polarization entanglement $|\Omega'\rangle = (|H\rangle_i|V\rangle_s + |V\rangle_i|H\rangle_s)/\sqrt{2}$, we perform a two-photon polarization interference measurement by varying the relative polarization angle between the two photons and recording the coincidence counts with a coincidence counting module. Specifically, in Figure 2b of the main text, a polarizer and two single-photon detectors are added to the idler arm and signal arm after the polarization entanglement module to perform coincidence measurements. The polarization axis of polarizer in idler arm is fixed at $0°$ or $45°$, while the polarization axis of polarizer in signal arm is continuously rotated. The corresponding interference results are shown in Fig. A2.

The interference fringe visibility $V$ is defined as [31]

$$V = \frac{C_{max} - C_{min}}{C_{max} + C_{min}} \tag{A2}$$

where $C_{max}$ and $C_{min}$ represent the maximum and minimum coincidence counts, respectively. The measured visibilities for the two polarization settings are $V_{0°} = 99.6 \pm 0.1\%$ and $V_{45°} = 96.1 \pm 0.1\%$, respectively. These high visibilities significantly exceed the $71\%$ threshold required for violating the Bell inequality [50], confirming the high quality of the generated polarization-entangled photon pairs.

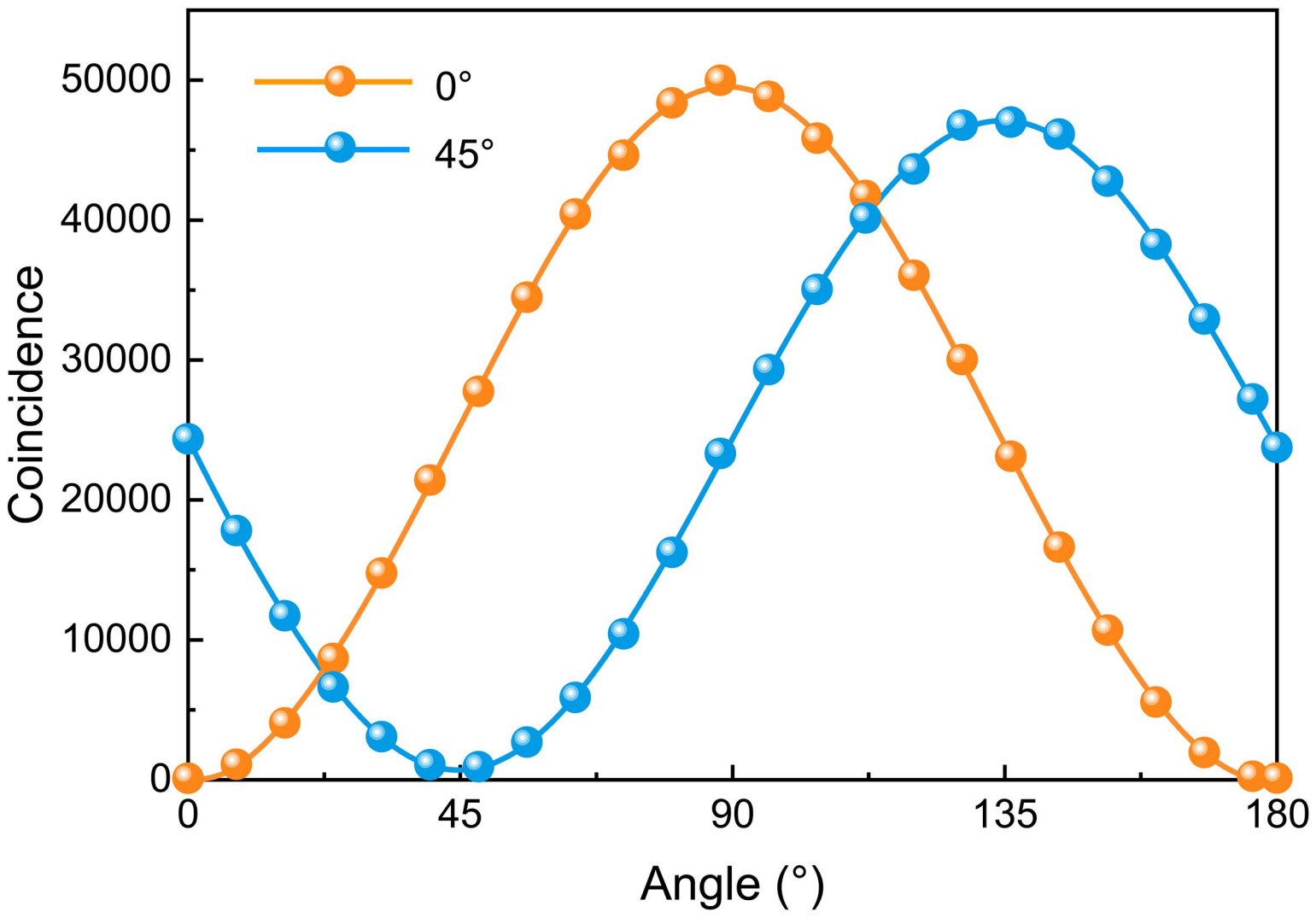

**Fig. A2 Experimental results of the two-photon polarization interference**. The polarization axis of polarizer in idler arm is fixed at 0° or 45°, while the polarization axis of polarizer in signal arm is continuously rotated from 0° to 180°.

## Appendix A3. Nonreciprocal polarization entanglement manipulation

The polarization state of the entangled photon pair (idler and signal photons) is $|\Omega\rangle = (|H\rangle_i|H\rangle_s + |V\rangle_i|V\rangle_s)/\sqrt{2}$, where $|H\rangle$ and $|V\rangle$ represent the $x$-polarized linearly polarized (XLP) and $y$-polarized linearly polarized (YLP) lights, and the subscript $i$ ($s$) represents the idler (signal) photon. Without additional polarization modulation (i.e., not employing polarization control elements) in the idler and signal arms, the polarization states of the entangled photons in both arms remain unchanged. For non-reciprocal polarization entanglement modulation, a magneto-optic crystal subjected to an external magnetic field is adopted in the idler arm. The schematic and principle of the MOM for unidirectional non-reciprocal polarization entanglement modulation is shown in Fig. A3. The magneto-optic modulator (MOM) consists of a Terbium gallium garnet (TGG) magneto-optic crystal (inside a magnetic field) and a pair of polarizers. When the entangled photon pair traverses the system along the forward direction (as shown in Fig. A3(a)), the photon of the idler arm is selected as $|H\rangle_i$ by polarizer $P_1$ ($\theta_1 = 0$), where $\theta_1$ is the angle between the principal axis of the polarizer and the $x$-axis. The idler photon is projected onto the horizontally polarized state can be expressed as

$$|\eta_F\rangle_i = |H\rangle_i \tag{A3}$$

It is worth noting that, under the coincidence measurement, the polarization projection of idler photons will cause signal photons to collapse into a predictable polarization state, which is calculated as

$$|\psi_F\rangle_S = \langle H|_i \Omega\rangle = |H\rangle_s \tag{A4}$$

In this process, the polarizer $P_1$ acts as a polarization generator, and its effect does not need to be considered in the total Jones matrix of MOM. Hence, the Jones matrix of the MOM in the idler arm can be expressed as

$$J_F = J_P(\theta_2) \cdot J_T(\theta_T) = \begin{bmatrix} cos^2\theta_2 & sin\theta_2 cos\theta_2 \\ sin\theta_2 cos\theta_2 & sin^2\theta_2 \end{bmatrix} \begin{bmatrix} cos\theta_T & -sin\theta_T \\ sin\theta_T & cos\theta_T \end{bmatrix} \tag{A5}$$

where $\theta_2$ is the angle between the principal axis of the polarizer $P_2$ and the $x$-axis, and $\theta_T$ is the polarization rotation angle produced by the TGG magneto-optic crystal.

For predesigned MOM (with $\theta_1 = 0$, $\theta_2 = \pi/4$ and $\theta_T = \pi/4$), the output polarization state of photon in the idler arm can be expressed as

$$|\psi_F\rangle_i = J_F|\eta_F\rangle_i = |D\rangle_i \tag{A6}$$

where $|D\rangle$ represents the linearly polarized light with the polarization angle of 45 degree with respect to $x$-axis. The photon in the idler arm serves as a trigger for time-gated coincidence detection on an intensified charge-coupled device (ICCD) placed in the signal arm.

When the entangled photon pair traverses the system along the backward direction (as shown in Fig. A3(b)), the photon of the idler arm is selected as $|A\rangle_i$ by polarizer $P_2$ ($\theta_2 = 3\pi/4$), where $|A\rangle$ represents the linearly polarized light with the polarization angle of 135 degree with respect to $x$-axis. Here, the principal axis of the polarizer $P_2$ is not change, but the working angle changes to $3\pi/4$ (due to the transformation of the coordinate axes) along the backward direction. The idler photon is projected onto the diagonally polarized state, which can be expressed as

$$|\eta_B\rangle_i = |A\rangle_i \tag{A7}$$

Noting that, when the photon of the idler arm is selected by polarizer $P_2$, the photon of the signal arm is collapsed. The polarization projection of idler photons will cause signal photons to collapse into the predictable polarization state, which is calculated as

$$|\psi_B\rangle_s = \langle A|_i \Omega\rangle = |A\rangle_s \tag{A8}$$

In this process, the polarizer $P_2$ acts as a polarization generator, and its effect does not need to be considered in the Jones matrix. Hence, the Jones matrix of the MOM in the idler arm can be expressed as

$$J_B = J_P(\theta_1) \cdot J_T(\theta_T) = \begin{bmatrix} cos^2\theta_1 & sin\theta_1 cos\theta_1 \\ sin\theta_1 cos\theta_1 & sin^2\theta_1 \end{bmatrix} \begin{bmatrix} cos\theta_T & -sin\theta_T \\ sin\theta_T & cos\theta_T \end{bmatrix} \tag{A9}$$

For predesigned MOM (with $\theta_1 = 0$, $\theta_2 = 3\pi/4$ and $\theta_T = \pi/4$), the output polarization state after the TGG magneto-optic crystal can be calculated as

$$|\psi_B\rangle_i = J_T|\eta_B\rangle_i = |V\rangle_i \tag{A10}$$

Noting that the polarizer $P_1$ is placed horizontally, which is completely block vertically polarized photons. Consequently, during the heralded imaging process, the backward-propagating photon in the idler arm is completely blocked. With no photon reaching the ICCD to serve as a trigger, the camera captures no image information from the signal photons.

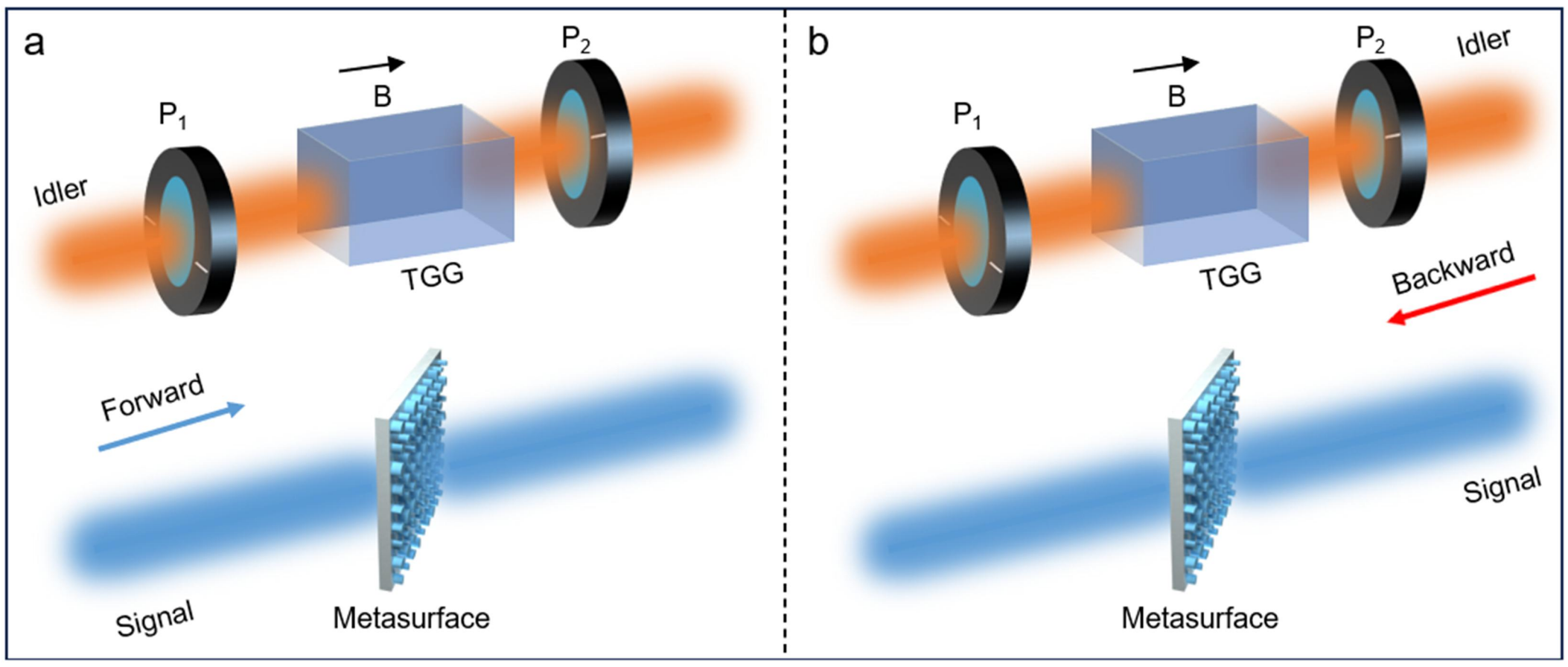

**Fig. A3 Schematic and principle of the MOM for non-reciprocal polarization entanglement modulation.** (a) The case of the MOM under forward entangled photon pair. (b) The case of the MOM under backward entangled photon pair. Here, P represents polarizer and B represents the magnetic field.

For the bidirectional nonreciprocal regime, the MOM is modified, which consists of a TGG magneto-optic crystal and a single polarizer (with the polarizer $P_1$ is removed), as shown in Fig. A4(a). When the entangled photon pair traverses the system along the forward direction, the Jones matrix of the MOM in the idler arm can be expressed as

$$J'_F = J_P(\theta_2) \cdot J_T(\theta_T) = \begin{bmatrix} cos^2\theta_2 & sin\theta_2 cos\theta_2 \\ sin\theta_2 cos\theta_2 & sin^2\theta_2 \end{bmatrix} \begin{bmatrix} cos\theta_T & -sin\theta_T \\ sin\theta_T & cos\theta_T \end{bmatrix} \tag{A11}$$

For forward incident entangled photon pair passing through the MOM (with $\theta_2 = \pi/4$ and $\theta_T = \pi/4$), the idler photons first pass through the TGG magneto-optic crystal. The output state of photon in the idler arm can be expressed as

$$|\psi'_F\rangle_i = (|D\rangle_i + |A\rangle_i)/\sqrt{2} \tag{A12}$$

In this process, the original quantum state is modulated by the TGG magneto-optic crystal, with the two bases are both rotated by 45 degree along the same direction. Therefore, the overall polarization-entangled state becomes

$$|\Omega'\rangle = (|D\rangle_i|H\rangle_s + |A\rangle_i|V\rangle_s)/\sqrt{2} \tag{A13}$$

After the polarization state of photon in the idler arm is selected as $|\psi'_F\rangle_i = |D\rangle_i$ by $P_2$, the signal photon collapses to

$$|\psi'_F\rangle_S = \langle D|_i\Omega'\rangle = |H\rangle_s \tag{A14}$$

For backward-propagating photon pair (as shown in Fig. A4(b)), the Jones matrix of the MOM in the idler arm can be expressed as

$$J'_B = J_T(\theta_T) \cdot J_P(\theta_2) = \begin{bmatrix} cos\theta_T & -sin\theta_T \\ sin\theta_T & cos\theta_T \end{bmatrix} \begin{bmatrix} cos^2\theta_2 & sin\theta_2 cos\theta_2 \\ sin\theta_2 cos\theta_2 & sin^2\theta_2 \end{bmatrix} \tag{A15}$$

When the entangled photon pair traverses the system along the backward direction, the photon of the idler arm is selected as $|A\rangle_i$ by polarizer $P_2$ ($\theta_2 = 3\pi/4$). The polarization state of the entangled idler photon can be expressed as

$$|\eta'_B\rangle_i = (|A\rangle_i \tag{A16}$$

When the photon of the idler arm is selected by polarizer $P_2$, the photon of the signal arm is collapsed. The corresponding collapsed polarization state in the signal arm can be expressed as

$$|\psi'_B\rangle_s = \langle A|_i\Omega\rangle = |A\rangle_s \tag{A17}$$

For predesigned MOM (with $\theta_2 = 3\pi/4$ and $\theta_T = \pi/4$), the output polarization state after the TGG magneto-optic crystal can be calculated as

$$|\psi'_B\rangle_i = J_T|\eta'_B\rangle_i = |V\rangle_i \tag{A18}$$

The photon in the idler arm serves as a trigger for time-gated coincidence detection on an ICCD placed in the signal arm. As a result, the signal photon impinges on the polarization-multiplexed metasurface hologram, reconstructing distinct quantum entangled holographic patterns when the photon pair travels through the system along the forward and backward paths, respectively.

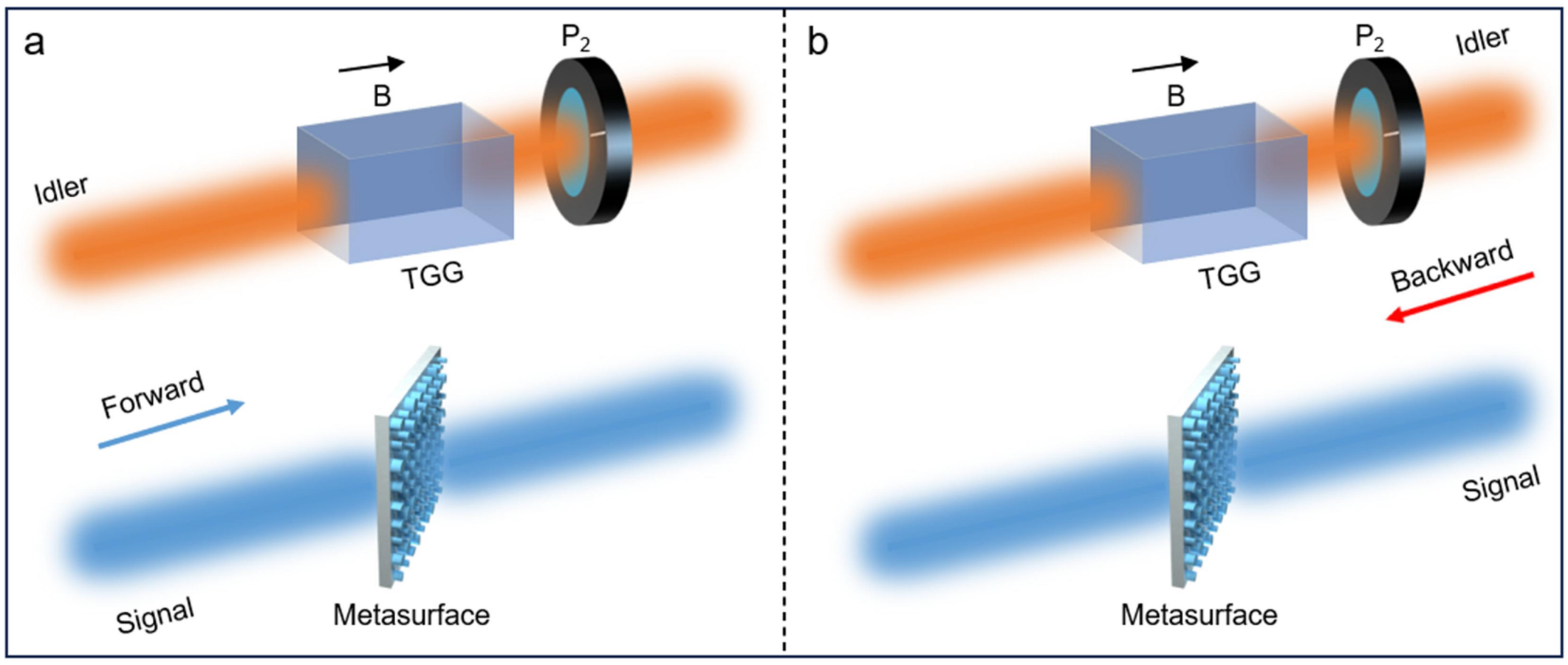

**Fig. A4 Schematic and principle of the MOM for non-reciprocal polarization entanglement modulation**. (a) The case of the MOM under forward entangled photon pair. (b) The case of the MOM under backward entangled photon pair. Here, P represents polarizer and B represents the magnetic field.

## Appendix A4. The performance of the generated holographic images

To quantitatively benchmark the reconstruction fidelity of generated holographic patterns, we adopt two standard image quality metrics, namely, the peak signal-to-noise ratio (PSNR). The mean square error (MSE) and PSNR can be defined as

$$MSE = \frac{1}{MN}\sum_{i=1}^{M}\sum_{j=1}^{N}[X(i,j) - Y(i,j)]^2, \quad PSNR = 10log_{10}(\frac{I^2}{MSE}) \tag{A19}$$

where $X(i,j)$ and $Y(i,j)$ denote pixel intensities of the target reference pattern and the reconstructed hologram, $M \times N$ is the image pixel dimension, and $I$ corresponds to the maximum grayscale value of the image.

According to Eq. A19, we calculated the PSNR of the classical holographic and quantum holographic reconstructed images in the main text. The numerically generated holographic reconstructions are employed as reference images for PSNR computation, given their high fidelity to the original images. Furthermore, experimental reconstructed holographic patterns show remarkable consistency performance with numerical results across both operating regimes. As shown in Fig. A5, the measured quantum holographic images exhibit higher PSNR values compared to their classical counterparts, indicating superior reconstruction quality with suppressed noise and minor structural distortion.

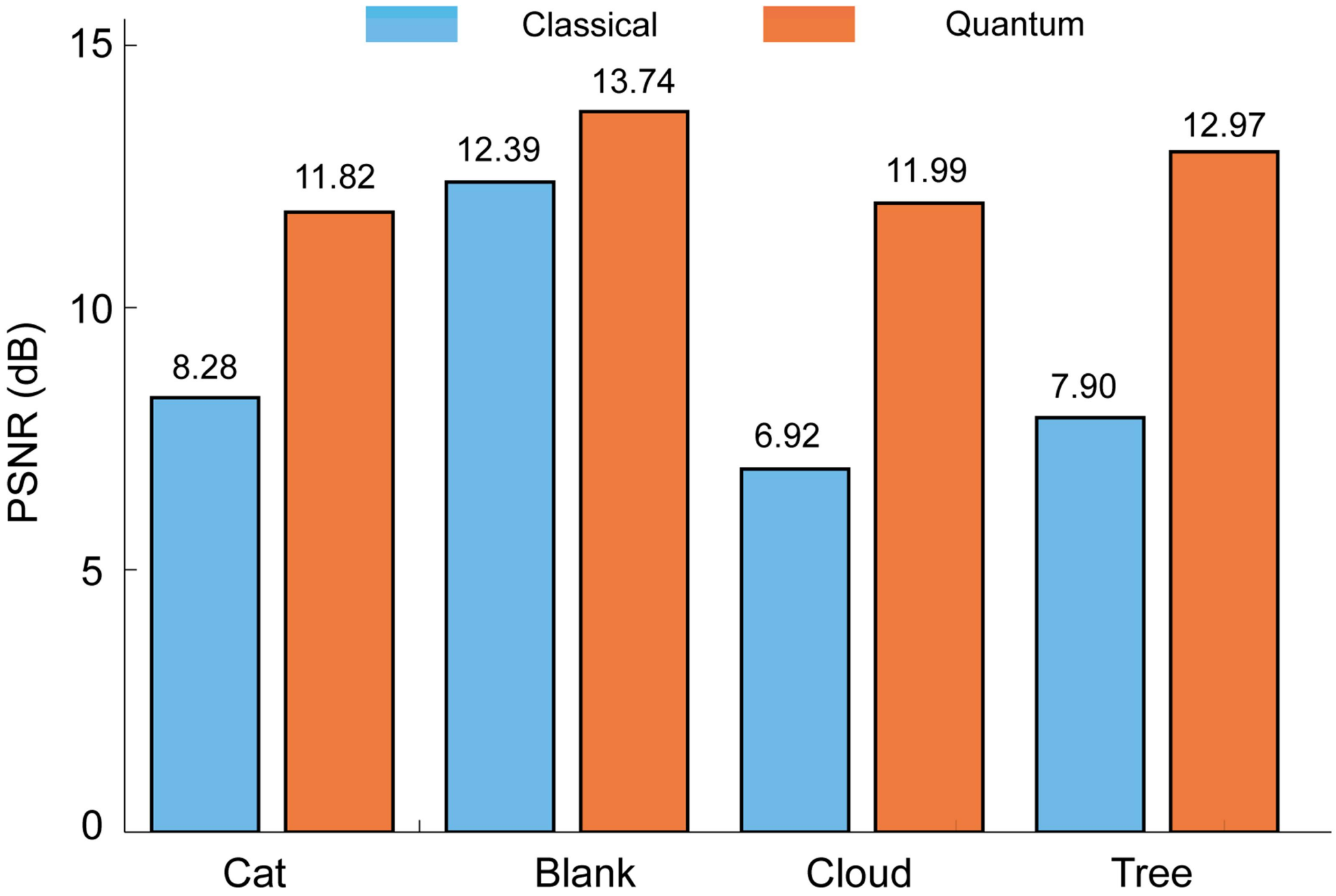

**Fig. A5 Calculated PSNR values for the measured classical holographic patterns and measured entangled holographic images.** Blue and orange represent the PSNR values of classical holographic and quantum holographic reconstructed images, respectively.

## Appendix A5. Classical reciprocity and quantum nonreciprocity properties

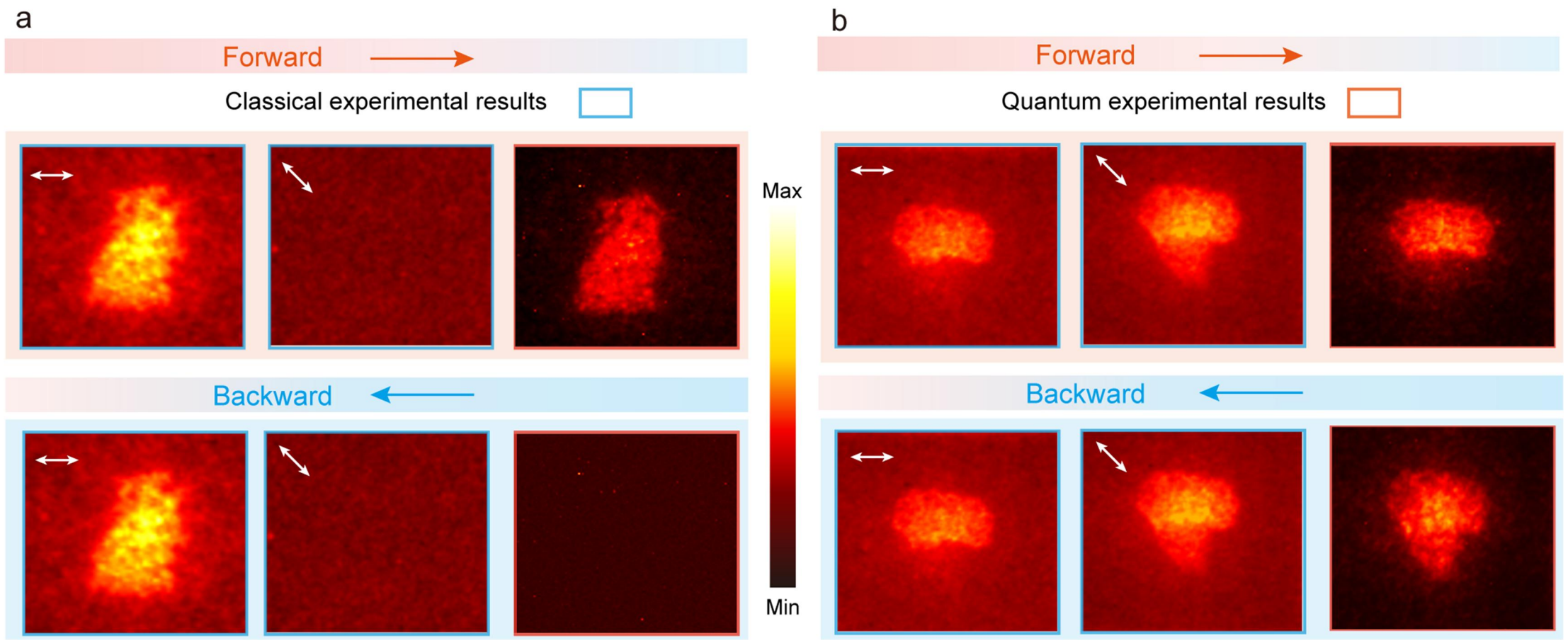

**Fig. A6 Experimental characterization of the nonreciprocal quantum entanglement meta-holograms.** (a) The measured classical holographic patterns and measured entangled holographic images of $M_1$ for the polarization-entangled photon pairs incident from the forward and backward directions, respectively. (b) The corresponding results of $M_2$ for the polarization-entangled photon pairs incident from the forward and backward directions, respectively. The white double arrow indicates the polarization state of the incident light.

Figures A6a and A6b show the classical laser measured and quantum photon pairs measured holographic images of meta-hologram $M_1$ and $M_2$, respectively. For the classical laser measured results, it can be observed that the holographic images are identical in both operational regimes, as the laser incident from the forward and backward propagation directions, respectively. For the quantum measured results, As the entangled photon pair traverses the system along the forward propagation direction, the reconstructed holographic images are distinct in both regimes. It is noteworthy that classical meta-holograms are inherently reciprocal, nevertheless, the quantum counterparts exhibit nonreciprocity.

## Appendix A6. Signal-to-noise ratio analysis in holography

Our holographic imaging experiments are performed under two distinct operational modes: direct acquisition and heralded acquisition. In the former case, the ICCD operates with an internal trigger, allowing both genuine signal photons and spurious background counts to be integrated continually over the exposure period. Under these conditions, the signal-to-noise ratio (SNR) takes the form [54]

$$R_D = \frac{N_i t}{\sqrt{N_i t + (N_b + N_d) t}} \tag{A20}$$

with $N_i$ representing the signal-induced count rate (per second per pixel), $t$ denoting the accumulation time, and $N_b$ and $N_d$ corresponding to the count rates from ambient stray light and detector dark events, respectively. When the incident photon flux is sufficiently low, the signal strength is on par with—or even outweighed by—the background noise, leading to severely degraded image quality.

For the heralded configuration, however, the ICCD relies on an external trigger. The corresponding SNR expression becomes [54]

$$R_H = \frac{h N_i t}{\sqrt{h N_i t + \varepsilon (N_b + N_d) t}} \tag{A21}$$

where the parameter $h$ quantifies the degree of photon-pair correlation, and $\varepsilon$ specifies the proportion of noise photons that happen to lie within the gated detection window. By restricting signal accumulation to a narrow temporal interval (4 ns), the system effectively rejects the vast majority of undesired background events, thereby yielding a markedly improved SNR. Further suppression of shot noise is anticipated to provide additional SNR gains.

**Table A1. SNR values under different signal counts**

| Counts of quantum mode | SNR of quantum mode | Counts of classical mode | SNR of quantum mode |
| --- | --- | --- | --- |
| 0.0000 | 0.0000 | 0.0000 | 0.0000 |
| 10.5787 | 2.8664 | 13.1060 | 0.3931 |
| 22.5933 | 4.3829 | 23.7133 | 0.7122 |
| 34.4553 | 5.4962 | 38.8647 | 1.1632 |
| 48.9207 | 6.6254 | 55.3780 | 1.6367 |
| 66.5247 | 7.7482 | 69.9340 | 2.0588 |
| 83.9187 | 8.8691 | 90.0300 | 2.6468 |
| 100.6980 | 9.7063 | 104.2507 | 3.0486 |

Quantum entangled meta-holography outperforms classical meta-holography by virtue of biphoton coincidence detection, which suppresses incoherent background noise and enables higher SNR holographic reconstruction under ultraweak photon flux. To verify this, we calculate the SNR of holographic imaging in the main text under the direct acquisition and heralded acquisition operational modes, which are respectively termed as classical and quantum modes. The corresponding SNR values of classical and quantum meta-holography under different signal counts are shown in Table A1.

## Appendix A7. Nonreciprocity of the quantum entanglement meta-holography

For conventional nonreciprocal transmission systems based on magneto-optic effects, people usually define a transmission nonreciprocity metric to quantify the intensity asymmetry between forward and backward light propagation [35]. The transmission nonreciprocity factor is formulated as $\tau = 10log_{10}(I_F/I_B)$, where $I_F$ and $I_B$ denote the normalized transmittance measured under forward and backward illumination at identical incident conditions, respectively. Such an intensity-only metric is incompatible with our nonreciprocal quantum holography, so we introduce a new figure of merit to quantify its unique nonreciprocal behavior.

To quantify the information asymmetry in nonreciprocal quantum holographic, we define an information nonreciprocity factor $\tau$ based on the normalized cross-correlation coefficient between forward-reconstructed and backward-reconstructed holographic images. Let $E_F$ and $E_B$ denote the light fields reconstructed under forward and backward biphoton illumination, respectively. The normalized two-dimensional correlation coefficient between the two images can be expressed as

$$C = \frac{\sum_{x,y}(E_F(x,y)-\bar{E}_F(x,y))(E_B(x,y)-\bar{E}_B(x,y))}{\sqrt{\sum_{x,y}|E_F(x,y)-\bar{E}_F(x,y)|^2}\sqrt{\sum_{x,y}|E_B(x,y)-\bar{E}_B(x,y)|^2}} \tag{A22}$$

The information nonreciprocity $\eta$ is further expressed as

$$\tau = 1 - |C| \tag{A23}$$

where $\tau$ ranges from 0 to 1. A value of $\tau \approx 0$ indicates identical forward and backward holographic patterns (reciprocal response), while $\tau \approx 1$ corresponds to fully uncorrelated reconstructed images, representing strong information nonreciprocity.

## Appendix A8. Performance of the quantum meta-holography for information encryption

Figures A7(a) shows the numerical calculated, classical measured and quantum measured holographic images of the meta-hologram used for optical information encryption. Leveraging the established experimental platform, we characterize entangled holographic reconstructions for polarization-entangled photon pairs illumination along forward and backward propagation paths, respectively. It can be observed that the holographic reconstruction operates in a nonreciprocal bidirectional regime, in which distinct entangled holographic images of a “lightning” and a “rocket” are reconstructed under forward and backward biphoton illumination, respectively. Figure A7(b) plots the information nonreciprocity factor $\gamma$ for the designed meta-hologram. The information nonreciprocity factor is relatively low for the bidirectional nonreciprocal meta-holography, as the target images are partially overlapped. We calculated the PSNR of the classical holographic and quantum holographic reconstructed images, as shown in Fig. A7(c). The relatively high PSNR values indicate that the numerical and experimental reconstructed holographic patterns show remarkable consistency performance. Moreover, the measured quantum holographic images exhibit higher PSNR values compared to their classical counterparts, indicating superior reconstruction quality with suppressed noise and minor structural distortion.

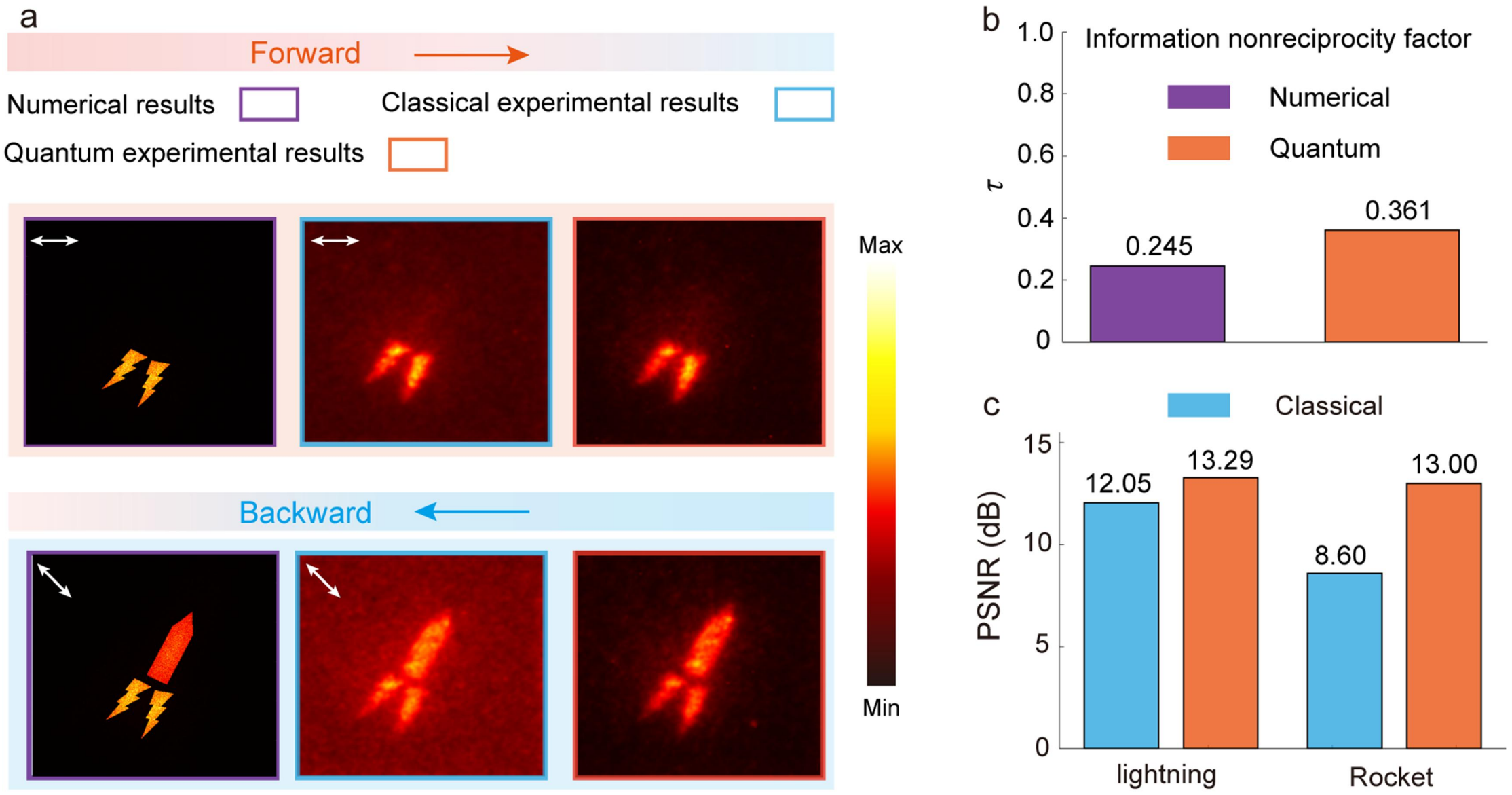

**Fig. A7 Performance of the nonreciprocal quantum meta-hologram for optical information encryption.** (a) The numerical calculated, measured classical holographic patterns and measured entangled holographic images of holographic images for the polarization-entangled photon pairs incident from the forward and backward directions, respectively. (b) Information nonreciprocity factor of the nonreciprocal entangled meta-holography. (c) Calculated PSNR values for the measured classical holographic patterns and measured entangled holographic images.

## Appendix A9. Demonstration of information encryption in a practical scenario

The proposed nonreciprocal quantum meta-holography exhibits promising potential for various quantum information processing applications, owing to its unidirectional information flow to block noise and prevent information leakage. As a proof of concept, we demonstrate a highly concealed and secure optical information transmission scheme in a practical scenario with complex background noise, as shown in Fig. A8. In such a terrible environment, the optical signals are either shielded or very easy to be detected by the enemy, and hence the quantum meta-holography operating under extremely weak light is a promising candidate for information transmission.

We first analyze the characteristics of classical, quantum, and quantum non-reciprocal meta-holography in the field of cryptography. Classical meta-holography typically requires intense coherent laser illumination, which suffers from metasurface thermal distortion and severe background noise. Restricted by reciprocal optics, it yields identical bidirectional holographic images and offers limited information security, as intercepted light fields can fully restore target patterns. Reciprocal entangled quantum meta-holography overcomes these drawbacks: coincidence detection suppresses background noise to enable single-photon-level low-light reconstruction, while nonlocally distributed entanglement provides inherent physical encryption (since any eavesdropping measurement will disturb the entangled states). Nevertheless, it still follows reciprocity, whereas the nonreciprocal quantum meta-holography breaks the reciprocity limit. It supports independent bidirectional pattern reconstruction, adding an extra directional multiplexing dimension unavailable in the other two schemes, and is suitable for secure command transmission under low-light surveillance conditions.

Then, as a representative case study, we demonstrate the transmission of a critical command (e.g., “parley”) from a commander to frontline unit in a simulated exercise scenario. The command information is first encoded into a dedicated pattern defined as the difference between two pre-designed images, and subsequently encrypted into a nonreciprocal quantum meta-hologram, namely the ciphertext, as illustrated in Fig. A8. For secure transmission, the fabricated meta-hologram sample and the MOM are carried by a robot dog and a drone, respectively. Upon successful acquisition of both the ciphertext and MOM, the decryption procedure is triggered instantaneously. The commander and the soldier share a set of agreed-upon command codes: the intensity patterns “rocket”, “pencil” and “lightning” indicate the command orders of “fire”, “parley” and “retreat”, respectively. According to the key, the meta-hologram sample is illuminated with a specific polarization-entangled photon pair from the forward and backward directions, and obtain two quantum holographic images (Appendix A7). Furthermore, the two reconstructed holographic images undergo a set difference processing, followed by consulting the pre-designed command code chart to decode the “parley” command. Meanwhile, the enemies will also attempt to intercept and decipher the command order. As illustrated in upper-right panel of Fig. A8, potential interception targets include the meta-hologram ciphertext, the MOM, or both. Nevertheless, it makes unauthorized recovery of the command information substantially more difficult or even impossible without access to the required quantum detection configuration and decoding parameters.

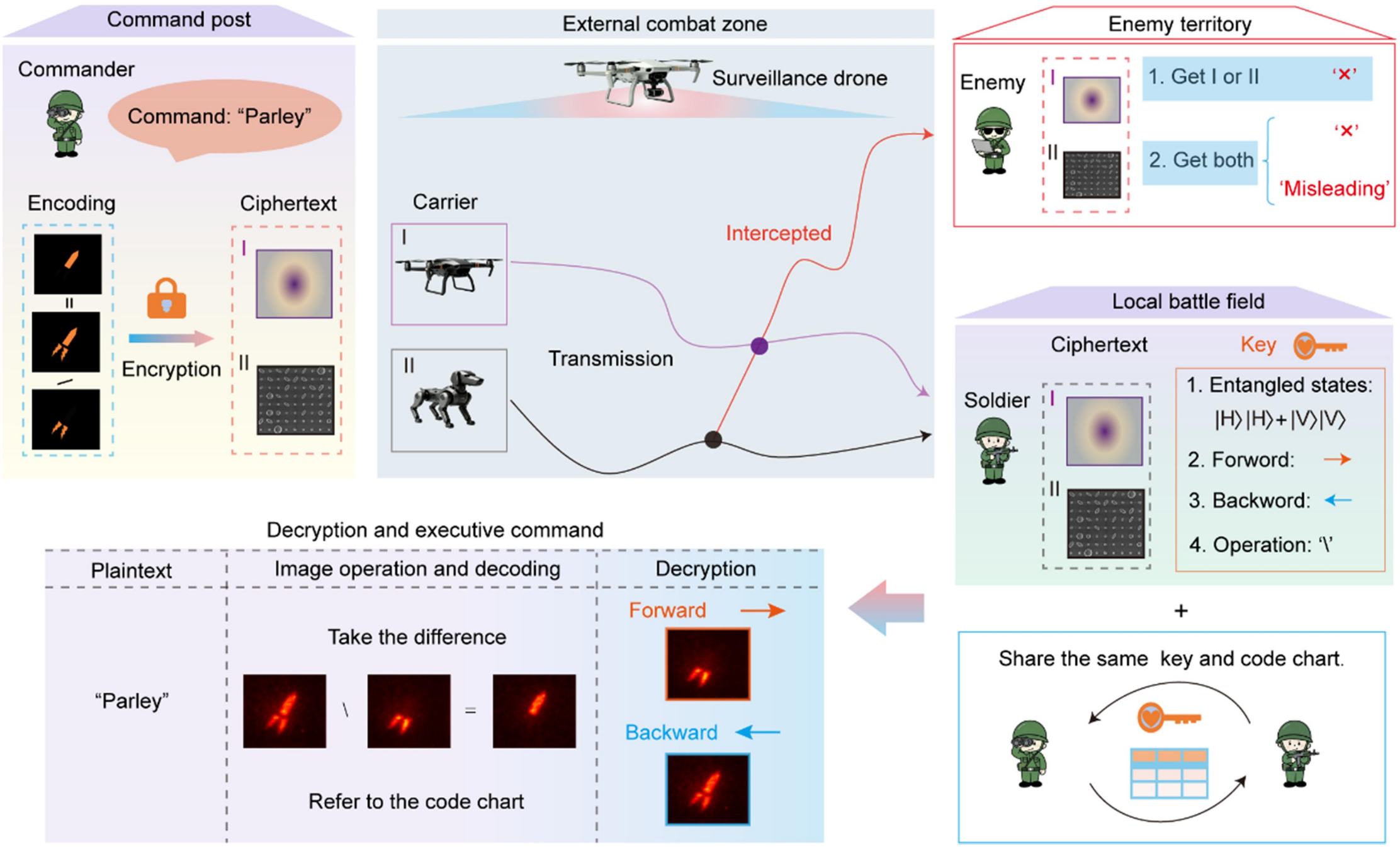

**Fig. A8. Demonstration of quantum information transmission in a practical scenario with complex background noise.** The command information is first encoded into a dedicated pattern and subsequently encrypted into a nonreciprocal quantum meta-hologram. For secure transmission, the fabricated meta-hologram sample and the MOM are carried by a robot dog and a drone, respectively. Upon successful acquisition of both the ciphertext and the MOM, the soldier decrypts the command information and executes it.